\documentclass[10pt, journal, letterpaper, twocolumn]{IEEEtran}
\usepackage{iftex}
\ifxetex
	\usepackage{newtxtext}
\fi
\ifdefined\pdfinclusioncopyfonts\pdfinclusioncopyfonts=1\fi

\usepackage{cite}
\usepackage{amsmath,amssymb,amsfonts,amsthm}
\usepackage{graphicx}
\usepackage[caption=false,font=footnotesize]{subfig}
\usepackage{epstopdf}
\usepackage{booktabs}
\usepackage{color}
\usepackage{multirow}
\usepackage{array}
\usepackage{float}
\usepackage{threeparttable}
\usepackage[table]{xcolor}
\usepackage[hidelinks]{hyperref}

\DeclareGraphicsExtensions{.eps,.pdf,.png,.jpg,.jpeg}
\newtheorem{theorem}{Theorem}

\newtheorem{remark}{Remark}

\allowdisplaybreaks[2]
\makeatletter
\newcommand{\TGCNmarginfont}{\normalfont\fontsize{9}{11}\selectfont}
\def\ps@tgcnpostprint{%
  \def\@oddhead{\TGCNmarginfont Submitted to IEEE Transactions on Green Communications and Networking (TGCN)\hfil}%
  \let\@evenhead\@oddhead
  \def\@oddfoot{\TGCNmarginfont THIS IS AN AUTHOR-CREATED POSTPRINT VERSION\hfil}%
  \let\@evenfoot\@oddfoot
}
\makeatother

\begin{document}

	\title{Energy-Efficient LEO Satellite-RIS Communications via Joint DoA Tracking and Eclipse-Aware Control}

	\author{Keyvan Aghababaiyan, \emph{Member, IEEE}%
		\thanks{The work of K. Aghababaiyan is supported in part by the European Union under the 2024 MSCA Postdoctoral Fellowship program (project no. 101207598).}
		\thanks{Keyvan Aghababaiyan is with the Universidad Miguel Hern\'{a}ndez de Elche, 03202 Elche, Spain (e-mail: kaghababaiyan@umh.es).}}

	\maketitle
	\pagestyle{tgcnpostprint}
	\thispagestyle{tgcnpostprint}

	\begin{abstract}
		Low-Earth-orbit (LEO) satellites can use reconfigurable intelligent surfaces (RISs) to reach shadowed ground terminals without excessive transmit power. However, fast orbital motion causes rapid direction-of-arrival (DoA) drift at the RIS. Frequent phase updates keep the reflected beam aligned, but pilot time and PIN-diode switching drain a solar-powered rooftop RIS. Slow updates save RIS energy, yet beam misalignment forces higher satellite transmit power and strains onboard batteries during Earth eclipse. This paper investigates joint DoA tracking, active subarray control, and eclipse-aware power allocation for a Ka-band LEO-RIS downlink. We combine three-dimensional orbital slew kinematics, planar array beamwidth scaling with static near-field focusing, measured PIN-diode power, and coupled satellite-RIS battery budgets. We derive a marginal-rate stopping law for the optimal update period, quantify an aperture-drift ceiling where activating fewer RIS elements raises energy efficiency near zenith, and design a real-time fractional Lyapunov drift-plus-penalty controller with exact one-dimensional global updates and strong queue stability. Multi-pass evaluations across sunlit, eclipse, and cloudy conditions show higher energy efficiency than full-panel and fixed-tracking baselines while keeping outage at zero across both batteries.
	\end{abstract}


	\section{Introduction}
	Low-Earth-orbit (LEO) constellations provide broadband and Internet-of-Things (IoT) access with lower propagation delay than geostationary relays \cite{3gpp38811, you2020massive}. At Ka-band frequencies, buildings and terrain block direct satellite-to-ground links, so urban ground terminals often lose line-of-sight access \cite{3gpp38811}. Reconfigurable intelligent surfaces (RISs) bypass these obstacles by steering incident satellite waves around blockages with low-power phase shifters \cite{wu2019intelligent, tang2021wireless}.

	Because rooftops and remote sites seldom offer wired power for large panels, recent hardware prototypes pair RIS panels with compact photovoltaic (PV) cells and local batteries to build autonomous solar-powered surfaces \cite{ntontin2023wireless, tishchenko2023autonomous}. Meanwhile, an orbiting LEO spacecraft relies on a finite onboard battery during Earth eclipse arcs, which cover about one-third of each orbit \cite{fraire2020battery, li2024battery}. Operating a LEO-RIS link under these two energy budgets creates a coupled physical trade-off driven by orbital motion. A 550\,km satellite travels at about 7.6\,km/s, producing an angular slew rate near zenith an order of magnitude higher than at low elevation \cite{ali1998doppler}.

	To keep the reflected beam pointed at the user, the RIS must track the satellite direction-of-arrival (DoA) and refresh its PIN-diode phases \cite{zheng2022intelligent, wang2024reconfigurable}. Frequent refreshes limit pointing loss, yet consume pilot airtime and dynamic switching energy on the RIS \cite{zappone2021overhead, wang2024reconfigurable}. Slow refreshes save RIS energy, yet the narrow beam of a large panel slips off the satellite and forces higher satellite transmit power. Even the active RIS element count $N$ trades off reflection gain ($N^2$) against narrower beamwidth ($1/\sqrt{N}$) and linear PIN-diode bias power \cite{wu2019intelligent, wang2024reconfigurable}. Table~\ref{tab:acronyms} lists key acronyms.

	\begin{table}[!t]
		\centering
		\caption{Summary of Key Acronyms}
		\label{tab:acronyms}
		\footnotesize
		\setlength{\tabcolsep}{4pt}
		\resizebox{\columnwidth}{!}{%
		\begin{tabular}{@{}llll@{}}
			\toprule
			\textbf{Acronym} & \textbf{Full Term} & \textbf{Acronym} & \textbf{Full Term} \\
			\midrule
			CPE & Customer Premises Equipment & MC & Monte Carlo \\
			DoA & Direction of Arrival & PIN & Positive-Intrinsic-Negative \\
			DoD & Depth of Discharge & PV & Photovoltaic \\
			EE & Energy Efficiency & RIS & Reconfigurable Intelligent Surface \\
			FL-DPP & Fractional Lyapunov Drift-Plus-Penalty & SoC & State of Charge \\
			LEO & Low-Earth Orbit & UPA & Uniform Planar Array \\
			NF/FF & Near-Field / Far-Field & ZOH & Zero-Order Hold \\
			\bottomrule
		\end{tabular}}
	\end{table}

	\subsection{Related Work}
	Prior work on RIS-aided satellite links, angular tracking, and green RIS hardware follows three connected threads.

	\subsubsection{RIS-Aided LEO Satellite Communications}
	Foundational work proved quadratic $O(N^2)$ passive gain \cite{wu2019intelligent}, preserved this scaling under discrete phase quantization \cite{wu2020beamforming}, and verified free-space RIS path-loss models in chamber tests \cite{tang2021wireless}. Building on those studies, Zheng \emph{et al.} \cite{zheng2022intelligent} designed cooperative passive beamforming and distributed estimation for RIS-aided LEO links, and Tekb{\i}y{\i}k \emph{et al.} \cite{tekbiyik2022reconfigurable} studied RIS support for high-frequency satellite links. Later works addressed integrated terrestrial-satellite networks \cite{dong2023intelligent}, multibeam hotspot capacity \cite{zheng2024ris}, multi-satellite interference control \cite{zheng2025cooperative}, and energy-efficient non-orthogonal multiple access (NOMA) downlinks \cite{khan2024ris}. These studies provide strong beamforming foundations, yet they analyze static snapshots or assume aligned beams across slots without modeling how orbital slew degrades a held RIS beam over time.

	\subsubsection{Angular Tracking and Reconfiguration Overhead}
	Because LEO channels are line-of-sight dominant, angular-domain estimation lowers training cost relative to full element-wise estimation \cite{you2020massive, aghababaiyan20183d}. Sparse and subspace DoA methods have been adapted to RIS-aided aerial relays \cite{chen2022efficient}, and manifold optimization has been applied to joint LEO-RIS tracking \cite{zheng2024leo}. From a green design perspective, Zappone \emph{et al.} \cite{zappone2021overhead} showed that training and phase-update overhead alter optimal RIS sizing and net energy efficiency (EE). These works establish the role of tracking overhead while leaving open joint selection of the physical DoA update period and active RIS aperture along a variable-slew pass.

	\subsubsection{RIS Power Models, Self-Sustainable Panels, and Satellite Batteries}
	Initial green RIS designs modeled per-element static bias power to maximize terrestrial EE \cite{huang2019reconfigurable}, later adding dynamic surface or element activation under imperfect channel state information \cite{yang2022energy, efrem2024robust}. Hardware measurements by Wang \emph{et al.} \cite{wang2024reconfigurable} separated PIN-diode RIS power into static controller load, active-cell bias, and dynamic reconfiguration draw. In parallel, wireless and solar harvesting architectures were built for autonomous RISs \cite{ntontin2023wireless, tishchenko2023autonomous, pan2022self, cheng2023self}. On the spacecraft side, battery-aware contact planning and eclipse power management were developed for LEO constellations \cite{fraire2020battery, li2024battery}. While each line addresses an important hardware limit, existing designs manage ground harvesting or spacecraft batteries in isolation instead of coordinating both energy budgets across sunlit, eclipse, and cloudy passes.

	\begin{figure*}[!t]
		\centering
		\includegraphics[width=0.56\textwidth]{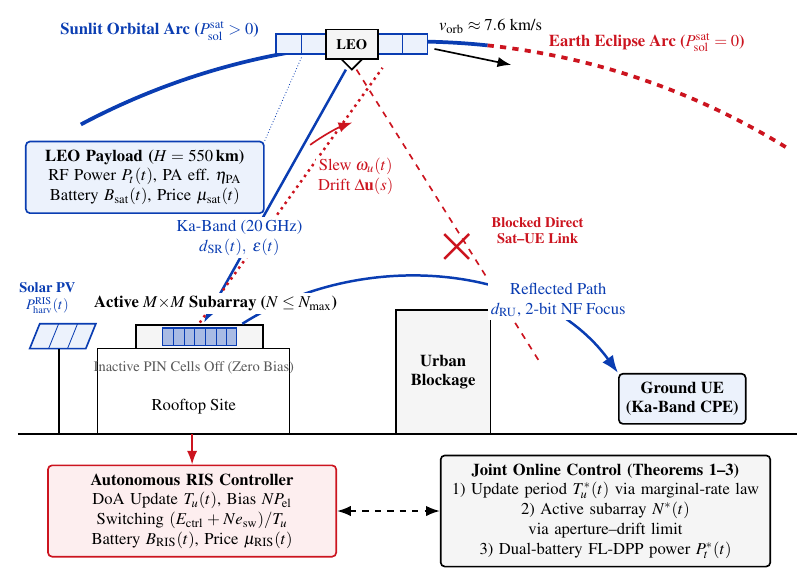}
		\caption{Ka-band LEO satellite downlink assisted by an autonomous solar-powered rooftop RIS. As the satellite traverses sunlit and Earth-eclipse arcs with angular slew rate $\omega_u(t)$, the online FL-DPP controller adjusts DoA update period $T_u^*(t)$, active $M\times M$ subarray size $N^*(t)$, and satellite RF power $P_t^*(t)$ using additive dual-battery prices $(\mu_{\text{sat}}, \mu_{\text{RIS}})$.}
		\label{fig:arch}
	\end{figure*}

	\subsection{Research Gap and Contributions}
	Uniting these three lines reveals an open green-networking gap: no prior work combines LEO orbital angular slew, planar beamwidth narrowing, PIN-diode holding and switching power, and coupled satellite-RIS solar batteries inside a stable online controller with formal proofs. Closing this gap lets the rooftop RIS and LEO satellite share energy load as elevation, cloud cover, and eclipse state evolve.

	This paper makes four contributions. First, we build a coupled electro-orbital downlink model uniting 3D pass kinematics, 2D uniform planar array (UPA) beam drift under zero-order hold (ZOH) DoA tracking, static near-field UE focusing, PIN-diode power, correlated Ka-band cloud attenuation, and dual batteries with safe depth-of-discharge (DoD) floors. Second, Theorem~1 proves strict quasiconcavity of weighted EE in $T_u$ with a marginal-rate stopping law, while Theorem~2 quantifies both Gaussian and exact 1D Dirichlet aperture-drift SNR ceilings explaining why partial subarrays ($N^* < N_{\max}$) raise EE near zenith. Third, Theorem~3 formulates a non-scale-invariant fractional Lyapunov drift-plus-penalty (FL-DPP) controller, reduces each frame's mixed-integer non-convex subproblem to an exact 1D global optimization over a closed feasible interval, and proves strong queue stability and long-term solar balance. Fourth, we validate the model against exact 2D Dirichlet and 25\,m per-element 2-bit near-field Monte Carlo (MC) trials, verify zero global optimality gap, and evaluate dual-battery stress, switching-energy sensitivity, and Jensen-margin accuracy across ten consecutive passes.

	Section~II presents the system model, Section~III formulates the FL-DPP controller, Section~IV derives Theorems~1--3 and Algorithm~1, Section~V discusses numerical results, and Section~VI concludes. Proofs appear in Appendices~A--C.

	\section{System Model}
	We consider a Ka-band downlink from a circular-orbit LEO satellite to a shadowed ground customer premises equipment (CPE) terminal assisted by a rooftop solar-powered RIS (Fig.~\ref{fig:arch}). Direct satellite-to-UE propagation is blocked by buildings \cite{3gpp38811, zheng2022intelligent}, while large LEO Doppler shifts ($\sim\pm 400$\,kHz) are pre-compensated at the satellite and CPE per 3GPP NTN procedures \cite{3gpp38811}. Time across consecutive visible passes is divided into frames of length $\Delta t$ indexed by $k \in \{0, \dots, K-1\}$, where orbital geometry is quasi-static within a frame while DoA tracking cycles of length $T_u \ll \Delta t$ execute inside each frame. Frame-level $(P_t, N, T_u)$ updates require only a few control bytes per $\Delta t = 10$\,s exchanged via the CPE and an existing low-rate control channel, with negligible power overhead.

	\subsection{Orbital Pass Kinematics and Angular Slew Rate}
	The satellite orbits at altitude $H$ above Earth radius $R_E$, giving orbital radius $R_{\text{orb}} = R_E + H$ and angular rate $\omega_{\text{orb}} = \sqrt{\mu_E / R_{\text{orb}}^3}$, where $\mu_E$ is Earth's gravitational parameter \cite{3gpp38811, ali1998doppler}. For a pass reaching peak elevation $\varepsilon_{\max} \in [\varepsilon_{\min}, \pi/2]$ at $t = 0$ above visibility mask $\varepsilon_{\min}$ \cite{3gpp38811}, the minimum geocentric angle is $\psi_{\min} = \arccos\!\big((R_E / R_{\text{orb}})\cos\varepsilon_{\max}\big) - \varepsilon_{\max}$ \cite{ali1998doppler}.

	In a local east-north-up Cartesian frame centered at the rooftop RIS, the satellite position $\mathbf{r}(t) = [x(t), y(t), z(t)]^T$ is \cite{ali1998doppler}
	\begin{align}
		x(t) &= R_{\text{orb}} \sin(\omega_{\text{orb}} t),\quad y(t) = R_{\text{orb}} \sin\psi_{\min} \cos(\omega_{\text{orb}} t), \nonumber \\
		z(t) &= R_{\text{orb}} \cos\psi_{\min} \cos(\omega_{\text{orb}} t) - R_E, \label{eq:kinematics}
	\end{align}
	giving slant range $d_{\text{SR}}(t) = \|\mathbf{r}(t)\|_2$, elevation $\varepsilon(t) = \arcsin(z(t)/d_{\text{SR}}(t))$, and direction-cosine vector $\mathbf{u}(t) = [x(t), y(t)]^T / d_{\text{SR}}(t)$. Its time derivative is $\dot{u}_i(t) = \allowbreak (\dot{r}_i(t) - u_i(t)\dot{d}_{\text{SR}}(t))/d_{\text{SR}}(t)$ for $i \in \{x, y\}$, where $\dot{d}_{\text{SR}} = \mathbf{r}^T \dot{\mathbf{r}} / d_{\text{SR}}$. The angular slew norm
	\begin{equation}
		\omega_u(t) = \|\dot{\mathbf{u}}(t)\|_2 = \sqrt{\dot{u}_x(t)^2 + \dot{u}_y(t)^2}
		\label{eq:slew}
	\end{equation}
	measures how fast the incident wave sweeps across the RIS phase aperture, rising by over $10\times$ from $\varepsilon = 20^\circ$ to $\varepsilon = 75^\circ$.

	\subsection{Cascaded Ka-Band Channel, Near-Field Focus, and Beam Drift}
	The rooftop RIS is a horizontal square UPA with up to $N_{\max} = M_{\max} \times M_{\max}$ PIN-diode cells spaced by $d_e = \lambda/2$, where $\lambda = c/f_c$ \cite{tang2021wireless, wang2024reconfigurable}. In each frame, the controller activates a centered square subarray of $N = M^2 \in \mathcal{N} = \{M_{\min}^2, \dots, M_{\max}^2\}$ cells and sets outer rings to a common reverse-bias off state with negligible DC draw; because reverse-biased cells reflect toward the specular angle instead of the shadowed UE, their coherent contribution at the UE is negligible \cite{wang2024reconfigurable, efrem2024robust}.

	At $f_c = 20$\,GHz ($\lambda = 1.5$\,cm) and full panel diagonal $D = \sqrt{2} M_{\max} d_e \approx 1.36$\,m, the Fraunhofer distance $2D^2/\lambda \approx 246$\,m exceeds $d_{\text{RU}} = 25$\,m, placing the ground UE in the radiative near field while the satellite remains far field ($d_{\text{SR}} \ge 550$\,km). Because both rooftop RIS and CPE are fixed, the outgoing spherical phase $\phi_{m,n}^{\text{out}} = \frac{2\pi}{\lambda}(d_{m,n}^{\text{RU}} - d_{\text{RU}})$ is calibrated once at installation using exact cell-to-UE distances $d_{m,n}^{\text{RU}}$, removing quadratic phase curvature while dynamic 2-bit updates track only the far-field incident satellite wave. With $d_{m,n}^{\text{RU}}/d_{\text{RU}} \in [0.986, 1.014]$, the per-element cascaded gain follows the chamber-verified model \cite{tang2021wireless} scaled by 2-bit phase quantization $\eta_q = \big(\frac{2^b}{\pi}\sin\frac{\pi}{2^b}\big)^2$ \cite{wu2020beamforming} and correlated Ka-band cloud attenuation $L_{\text{cld}}(k) \ge 1$ \cite{3gpp38811}:
	\begin{equation}
		\beta_q(t) = \frac{G_t G_r G_{\text{el}} (\lambda/2)^2 \lambda^2 \sin\varepsilon(t)\, F_r |\Gamma|^2 \eta_q}{64\pi^3 d_{\text{SR}}(t)^2 d_{\text{RU}}^2\, L_{\text{cld}}(k)},
		\label{eq:betaq}
	\end{equation}
	where $G_t, G_r$ are satellite and UE antenna gains \cite{3gpp38811}, $G_{\text{el}} = \pi$ \cite{tang2021wireless}, $\sin\varepsilon(t)$ and $F_r$ are incident and reflected obliquity factors \cite{tang2021wireless}, and $|\Gamma|^2$ is PIN-diode reflection efficiency \cite{wang2024reconfigurable}. With bandwidth $B$ and noise $\sigma_n^2 = k_B T_{\text{sys}} B$ \cite{3gpp38811}, peak aligned SNR is $\gamma_{\text{peak}}(P_t, N) = P_t \beta_q(t) N^2 / \sigma_n^2$. Section~V validates (\ref{eq:betaq}) against exact per-element 25\,m near-field 2-bit phase focusing.

	To avoid GNSS/ephemeris receivers and precision attitude sensors on a low-cost solar RIS, the panel runs autonomous ZOH DoA tracking in cycles of length $T_u \in [T_{u,\min}, T_{u,\max}]$ with $T_{u,\min} > \tau_p$. (Section~V also benchmarks ephemeris-aided midpoint aiming, where velocity prediction halves drift error.) Over $[0, \tau_p]$, a dedicated fixed sensing chain on the RIS controller estimates $\hat{\mathbf{u}}(0) = \mathbf{u}(0) + \boldsymbol{\xi}$ via sparse or subspace DoA estimation \cite{ntontin2023wireless, aghababaiyan20183d, chen2022efficient, zheng2022intelligent}, with isotropic RMS error $\boldsymbol{\xi} \sim \mathcal{N}(\mathbf{0}, \frac{\sigma_u^2}{2}\mathbf{I}_2)$, and latches the 2-bit phases. Because sensing uses this fixed hardware front end, both $\sigma_u$ and $E_{\text{ctrl}}$ stay independent of active reflective subarray size $N$. Over $s \in [\tau_p, T_u]$, phase weights stay fixed while the satellite moves, so offset grows as $\Delta\mathbf{u}(s) = \dot{\mathbf{u}}(t) s + \boldsymbol{\xi}$.

	For a centered $M \times M$ half-wavelength UPA, the exact normalized array gain is the squared 2D Dirichlet kernel:
	\begin{equation}
		G_{\text{UPA}}(M; \Delta\mathbf{u}) = \prod_{i \in \{x,y\}} \left( \frac{\sin\!\left(\frac{\pi}{2} M \Delta u_i\right)}{M \sin\!\left(\frac{\pi}{2} \Delta u_i\right)} \right)^2.
		\label{eq:dirichlet}
	\end{equation}
	Expanding $\sin(Mz)/(M\sin z) = 1 - \frac{M^2-1}{6}z^2 + O(z^4)$ and squaring gives the smooth main-lobe approximation
	\begin{equation}
		G_{\text{UPA}}(M; \Delta\mathbf{u}) \approx e^{-c_N \|\Delta\mathbf{u}\|^2},\ c_N \triangleq \frac{\pi^2 (N - 1)}{12},
		\label{eq:gauss_beam}
	\end{equation}
	with $N = M^2$. Taking the exact expectation over $\boldsymbol{\xi}$ yields
	\begin{equation}
		\mathbb{E}_{\boldsymbol{\xi}}\!\left[e^{-c_N \|\dot{\mathbf{u}} s + \boldsymbol{\xi}\|^2}\right] = \eta_{\text{est}}(N)\exp\!\big(-\alpha_N s^2\big),
		\label{eq:avg_beam}
	\end{equation}
	where
	\begin{equation}
		\eta_{\text{est}}(N) \triangleq \frac{1}{1 + c_N \sigma_u^2}, \qquad \alpha_N \triangleq \frac{c_N \omega_u(t)^2}{1 + c_N \sigma_u^2}.
		\label{eq:eta_alpha}
	\end{equation}
	Including pilot airtime overhead $(T_u - \tau_p)/T_u$ \cite{zappone2021overhead}, substituting (\ref{eq:avg_beam}) inside $\log_2(1 + \cdot)$ gives the tractable Jensen-based analytical rate surrogate
	\begin{equation}
		\bar{R}(P_t, N, T_u) = \frac{B}{T_u} \int_{\tau_p}^{T_u} r(s; P_t, N)\, ds,
		\label{eq:rate}
	\end{equation}
	where $r(s; P_t, N) = \log_2\!\big(1 + \gamma_{\text{eff}}(P_t, N) e^{-\alpha_N s^2}\big)$ and $\gamma_{\text{eff}}(P_t, N) = (P_t \beta_q(t) N^2 / \sigma_n^2)\eta_{\text{est}}(N)$. By Jensen's inequality, $\bar{R} \ge \mathbb{E}_{\boldsymbol{\xi}}[R_{\text{inst}}]$; to safeguard ergodic QoS near $R_{\min}$, the controller enforces $\bar{R} \ge (1 + \delta) R_{\min}$ with guard margin $\delta = 2\%$, verified via sample-first MC trials in Section~V.

	\subsection{Hardware Power Consumption and Dual-Battery Dynamics}
	On the LEO satellite, payload power for the served beam follows \cite{isheden2012framework, 3gpp38811}
	\begin{equation}
		P_{\text{sat}}(P_t) = \frac{P_t}{\eta_{\text{PA}}} + P_{\text{cir,sat}},
		\label{eq:psat}
	\end{equation}
	where $\eta_{\text{PA}} \in (0, 1]$ is solid-state power amplifier (SSPA) efficiency, $P_{\text{cir,sat}}$ is static beam RF and baseband power, and $P_t \in [P_{\min}, P_{\max}]$.

	On the rooftop RIS, PIN-diode measurements \cite{wang2024reconfigurable, ntontin2023wireless} separate standby controller draw, active-cell DC holding bias, and periodic reconfiguration energy:
	\begin{equation}
		P_{\text{RIS}}(N, T_u) = \underbrace{P_{\text{stat}} + N P_{\text{el}}}_{P_{\text{hold}}(N)} + \frac{E_{\text{ctrl}} + N e_{\text{sw}}}{T_u},
		\label{eq:pris}
	\end{equation}
	where $P_{\text{stat}}$ is standby regulator/MCU draw, $P_{\text{el}}$ is average DC bias per active 2-bit PIN-diode cell \cite{wang2024reconfigurable}, $E_{\text{ctrl}}$ is per-update DoA sensing and wake-up energy \cite{ntontin2023wireless}, and $e_{\text{sw}}$ captures full serial shift-register clocking and charge-pump driver switching energy per active cell per refresh cycle \cite{wang2024reconfigurable} (Section~V sweeps $e_{\text{sw}}$ down to $0.1\times$ to test sensitivity).

	Both ends rely on finite batteries with a safe minimum SoC floor $\text{SoC}_{\min}$ (maximum DoD $1 - \text{SoC}_{\min}$) \cite{fraire2020battery, li2024battery}. Here $B_{\text{sat}}^{\max}$ and $P_{\text{sol}}^{\text{sat}}$ denote the per-beam satellite battery slice and solar allocation assigned to this link \cite{fraire2020battery, li2024battery}. In frame $k$, the satellite harvests $P_{\text{harv}}^{\text{sat}}(k) = \mathbb{I}_{\text{sun}}(k) P_{\text{sol}}^{\text{sat}}$ ($\mathbb{I}_{\text{sun}} = 0$ during eclipse), and the RIS harvests $P_{\text{harv}}^{\text{RIS}}(k) = A_{\text{pv}} \eta_{\text{pv}} G_{\text{sun}}(k)$ \cite{tishchenko2023autonomous}. Physical batteries update via
	\begin{equation}
		B_j(k+1) = \operatorname{clip}\!\big(B_j(k)+(P_{\text{harv}}^{j}(k)-P_j(k))\Delta t, 0, B_j^{\max}\big),
		\label{eq:batt}
	\end{equation}
	for $j \in \{\text{sat}, \text{RIS}\}$, plus identical inter-pass idle trickle recharge between passes. Safe operation enforces causality caps $P_j(k) \le P_j^{\text{cap}}(k)$, where
	\begin{equation}
		P_j^{\text{cap}}(k) \triangleq \frac{[B_j(k) - \text{SoC}_{\min} B_j^{\max}]^+}{\Delta t} + P_{\text{harv}}^j(k),
		\label{eq:cap}
	\end{equation}
	and $[x]^+ = \max(0, x)$. When no tuple satisfies (\ref{eq:cap}) and the QoS floor, the frame enters standby outage drawing $(P_{\text{sat}}^{\text{stby}}, P_{\text{RIS}}^{\text{stby}})$.

	\section{Fractional Lyapunov Dual-Battery Control}
	Across consecutive sunlit, eclipse, and cloudy passes, our goal is to maximize long-term physical system EE:
	\begin{equation}
		\max\ \eta_{\text{EE}} \triangleq \frac{\liminf_{K\to\infty}\frac{1}{K}\sum_{k=0}^{K-1}\mathbb{E}[\bar{R}(k)]}{\limsup_{K\to\infty}\frac{1}{K}\sum_{k=0}^{K-1}\mathbb{E}[P_{\text{sat}}(k) + P_{\text{RIS}}(k)]}
		\label{eq:long_ee}
	\end{equation}
	subject to per-frame QoS $\bar{R}(k) \ge (1+\delta)R_{\min}$, causality caps (\ref{eq:cap}), and long-term solar balance $\limsup_{K\to\infty}\frac{1}{K}\sum_{k=0}^{K-1}\mathbb{E}[P_j(k) - \bar{P}_j(k)] \le 0$ for $j \in \{\text{sat}, \text{RIS}\}$.

	To enforce solar balance online without future cloud or pass knowledge, we maintain two virtual energy-debt queues \cite{neely2010stochastic} for $j \in \{\text{sat}, \text{RIS}\}$:
	\begin{equation}
		Z_j(k+1) = \big[Z_j(k) + (P_j(k) - \bar{P}_j(k))\Delta t\big]^+,
		\label{eq:vqueue}
	\end{equation}
	with inter-pass harvest credited to $Z_j$ between passes, where $\bar{P}_{\text{sat}}$ is the orbit-averaged sustainable satellite beam budget and $\bar{P}_{\text{RIS}}(k)$ tracks local solar harvest. Instead of a scale-invariant weighted power ratio (which cannot throttle total power when both $Z_{\text{sat}}$ and $Z_{\text{RIS}}$ grow together), we apply Neely's fractional Lyapunov drift-plus-penalty (FL-DPP) framework \cite{neely2010stochastic}. Let $\theta(k) = \frac{\sum_{\tau=0}^{k-1}\bar{R}(\tau)}{\sum_{\tau=0}^{k-1}(P_{\text{sat}}(\tau)+P_{\text{RIS}}(\tau))}$ denote the running time-averaged system EE (in bits/J, initialized at $\theta_0$). Defining Lyapunov function $L(\mathbf{Z}) = \frac{1}{2}\sum_{j}\frac{\kappa_j}{B_j^{\max}} Z_j^2$ (in Joules, with dimensionless $\kappa_j$) and trade-off weight $V_0 > 0$ (in J/Mbit, i.e., $10^{-6}$\,J/bit), minimizing the drift-plus-penalty upper bound in frame $k$ (augmented by a dimensionless SoC reserve barrier) is equivalent to solving the additive problem $\mathcal{P}_k$:
	\begin{align}
		\mathcal{P}_k:\ \max_{P_t, N, T_u}\ & \Phi_k \triangleq \bar{R}(P_t, N, T_u) - \mu_{\text{sat}}(k) P_{\text{sat}}(P_t) \nonumber \\
		&\qquad\quad - \mu_{\text{RIS}}(k) P_{\text{RIS}}(N, T_u) \label{eq:obj} \\
		\text{s.t.}\ & \bar{R}(P_t, N, T_u) \ge (1 + \delta) R_{\min}, \label{eq:c_rate} \\
		& P_{\min} \le P_t \le P_t^{\text{hi}}(k) \triangleq \min\!\big(P_{\max},\, P_{\text{sat}}^{\text{rf,cap}}(k)\big), \label{eq:c_pt} \\
		& P_{\text{RIS}}(N, T_u) \le P_{\text{RIS}}^{\text{cap}}(k), \label{eq:c_pris} \\
		& T_{u,\min} \le T_u \le T_{u,\max}, \quad N \in \mathcal{N}, \label{eq:c_dom}
	\end{align}
	where $P_{\text{sat}}^{\text{rf,cap}}(k) = \eta_{\text{PA}}[P_{\text{sat}}^{\text{cap}}(k) - P_{\text{cir,sat}}]^+$, and the additive dual energy prices (in Mbits/J, since $\kappa_j/V_0$ and $\rho_j/V_0$ have units of Mbits/J) are
	\begin{equation}
		\mu_j(k) = \theta(k) + \frac{\kappa_j Z_j(k)}{V_0 B_j^{\max}} + \frac{\rho_j(k)}{V_0}\!\left(\frac{[s_{0,j} - \text{SoC}_j(k)]^+}{s_{0,j} - \text{SoC}_{\min}}\right)^{\!2},
		\label{eq:mu_price}
	\end{equation}
	with $\text{SoC}_j(k) = B_j(k)/B_j^{\max}$, headroom thresholds $(s_{0,\text{sat}}, s_{0,\text{RIS}}) = (s_0, r_0)$, and higher satellite barrier $\rho_{\text{sat}}(k)$ in eclipse than in sunlight. When both batteries hold ample reserve ($Z_j = 0$, $\text{SoC}_j \ge s_{0,j}$), $\mu_{\text{sat}} = \mu_{\text{RIS}} = \theta(k)$, so (\ref{eq:obj}) matches exact Dinkelbach fractional EE maximization \cite{dinkelbach1967nonlinear}. During eclipse, $\mu_{\text{sat}} > \mu_{\text{RIS}}$ expands active RIS aperture and tightens $T_u$ to cut satellite RF power; under clouds, $\mu_{\text{RIS}} > \mu_{\text{sat}}$ trims active RIS cells and relaxes $T_u$; when both come under stress together, both $\mu_{\text{sat}}$ and $\mu_{\text{RIS}}$ rise above $\theta(k)$, throttling total power on both ends. Constraint (\ref{eq:c_pris}) is equivalent to $P_{\text{hold}}(N) < P_{\text{RIS}}^{\text{cap}}(k)$ and $T_u \ge T_{u,\text{lo}}(N) \triangleq \max\!\big(T_{u,\min},\, (E_{\text{ctrl}}+Ne_{\text{sw}})/(P_{\text{RIS}}^{\text{cap}} - P_{\text{hold}}(N))\big)$.

	\section{Analytical Theorems and Online Controller}
	We first characterize single-instant tracking and aperture physics in Theorems~1--2, then prove exact 1D global optimization and strong dual-battery stability for $\mathcal{P}_k$ in Theorem~3.

	\subsection{Optimal DoA Update Period and Marginal-Rate Law}
	For fixed $(P_t, N)$ and non-negative weights $(\lambda_{\text{sat}}, \lambda_{\text{RIS}})$, let $P_b \triangleq \lambda_{\text{sat}} P_{\text{sat}}(P_t) + \lambda_{\text{RIS}} P_{\text{hold}}(N) > 0$ and $E_u \triangleq \lambda_{\text{RIS}}(E_{\text{ctrl}} + N e_{\text{sw}}) \ge 0$. Canceling $1/T_u$ gives the single-instant weighted EE
	\begin{equation}
		\text{EE}_w(T_u) = \frac{B \int_{\tau_p}^{T_u} r(s; P_t, N)\, ds}{P_b T_u + E_u}.
		\label{eq:ee_tu}
	\end{equation}

	\begin{theorem}[Exact Marginal-Rate Stopping Law for $T_u^*$]
		For any fixed $(P_t, N)$ with $\omega_u(t) > 0$ and $T_{u,\min} > \tau_p$, $\text{EE}_w(T_u)$ in (\ref{eq:ee_tu}) is strictly quasiconcave on $(\tau_p, \infty)$ and attains a unique unconstrained global maximizer $T_u^* \in (\tau_p, \infty)$ solving
		\begin{equation}
			h(T_u) \triangleq r(T_u)\!\left(T_u + \frac{E_u}{P_b}\right) - \int_{\tau_p}^{T_u} r(s)\, ds = 0,
			\label{eq:thm1}
		\end{equation}
		which is equivalent to the marginal-value rule
		\begin{equation}
			B\, r(T_u^*) = P_b \cdot \text{EE}_w(T_u^*).
			\label{eq:marginal}
		\end{equation}
		On $[T_{u,\text{lo}}, T_{u,\max}]$, the unique constrained optimum is $\operatorname{clip}(T_u^*, T_{u,\text{lo}}, T_{u,\max})$. Setting $E_u = 0$ yields the unique rate-maximizing period $T_u^{\mathrm{rmax}}$ of $\bar{R}(P_t, N, T_u)$.
	\end{theorem}

	\begin{IEEEproof}
		See Appendix~A.
	\end{IEEEproof}

	Equation (\ref{eq:marginal}) gives a clear physical rule: refresh the DoA estimate right when the drifting instantaneous rate $B r(T_u^*)$ drops to baseline holding power $P_b$ times cycle-average EE.

	\begin{remark}[Local Cubic-Root Scaling Law]
		Let $R_0 = \log_2(1 + \gamma_{\text{eff}})$ and $\kappa = \frac{\gamma_{\text{eff}}}{1+\gamma_{\text{eff}}}\frac{\alpha_N}{\ln 2}$. Using $r(s) \approx R_0 - \kappa s^2$ in (\ref{eq:thm1}) with $\tau_{\text{eq}} = E_u/P_b \ll T_u$ yields
		\begin{equation}
			T_u^* \approx \left(\frac{3 R_0 (\tau_p + E_u / P_b)}{2\kappa}\right)^{\!1/3} \!\propto \left(\frac{\tau_p + E_u / P_b}{N \omega_u(t)^2}\right)^{\!1/3}.
			\label{eq:cubic}
		\end{equation}
		Faster orbital slew compresses $T_u^*$ as $\omega_u^{-2/3}$. Over a local range where $R_0$ and $E_u/P_b$ vary at a mild rate with $N$, larger active aperture compresses $T_u^*$ near $N^{-1/3}$ due to beam narrowing, while higher switching energy $E_u$ lengthens $T_u^*$. Relation (\ref{eq:cubic}) provides a warm start for Newton root-finding on (\ref{eq:thm1}).
	\end{remark}

	\subsection{Aperture-Drift Ceiling and Active Subarray Sizing}
	Unlike static terrestrial links where passive gain rises without bound as $O(N^2)$ \cite{wu2019intelligent}, LEO orbital motion pits beam narrowing against aperture gain.

	\begin{theorem}[Aperture-Drift Ceilings and Finite Optimal Subarray]
		Consider continuous relaxation $N \ge 1$ for fixed $(P_t, T_u)$ with $\omega_u(t) > 0$.
		\begin{enumerate}
			\item In the low-estimation-noise regime ($c_N \sigma_u^2 \ll 1$), instantaneous aligned SNR at elapsed time $s > 0$ is unimodal in $N$ on $N \ge 1$ under the Gaussian main-lobe model and within the main lobe ($N < 4/(\omega_u(t)^2 s^2)$) under the exact 1D along-track Dirichlet kernel (at $t=0$ where $\dot{u}_y = 0$), peaking at the finite ceilings
			\begin{align}
				N_{\mathrm{SNR}}^{\mathrm{G}}(s) &= \frac{24}{\pi^2 \omega_u(t)^2 s^2}, \nonumber \\
				N_{\mathrm{SNR}}^{\mathrm{exact}}(s) &= \frac{4 z_0^2}{\pi^2 \omega_u(t)^2 s^2} \approx \frac{16.46}{\pi^2 \omega_u(t)^2 s^2},
				\label{eq:nsnr}
			\end{align}
			where $z_0 \approx 2.029$ is the first positive root of $\tan z_0 = -z_0$. Past these peaks (up to the first null for the exact kernel), adding RIS elements lowers received SNR.
			\item For any $\sigma_u \ge 0$ and positive PIN-diode power ($P_{\mathrm{el}} > 0$ or $e_{\mathrm{sw}} > 0$), $\text{EE}_w(N)$ satisfies $\lim_{N\to\infty}\text{EE}_w(N) = 0$ and attains a finite global maximum $N^* < \infty$.
		\end{enumerate}
	\end{theorem}

	\begin{IEEEproof}
		See Appendix~B.
	\end{IEEEproof}

	Theorem~2 clarifies two distinct effects that bound $N^*$: linear PIN-diode bias caps $N^*$ even in static links ($\omega_u = 0$), while orbital slew creates an instantaneous SNR ceiling (\ref{eq:nsnr}) that pulls the cycle-averaged EE optimum further inward near zenith. Notice that $N_{\text{SNR}}^{\text{exact}}(s)$ peaks even earlier than the Gaussian estimate (by about $31\%$), making partial subarray activation even more important for physical apertures.

	\subsection{Exact 1D Global Solver and Strong Queue Stability}
	Unlike biconcave alternating updates that only assure stationary points on $(P_t, T_u)$, we find the global optimum of $\mathcal{P}_k$ in (\ref{eq:obj})--(\ref{eq:c_dom}) via exact 1D reduction and prove strong Lyapunov stability.

	\begin{theorem}[Exact 1D Global Reduction and Strong Stability]
		Consider problem $\mathcal{P}_k$ in (\ref{eq:obj})--(\ref{eq:c_dom}) for fixed $N \in \mathcal{N}$ with $P_{\mathrm{hold}}(N) < P_{\mathrm{RIS}}^{\mathrm{cap}}(k)$ and $P_t^{\mathrm{hi}}(k) \ge P_{\min}$:
		\begin{enumerate}
			\item \emph{Exact Feasible Interval:} Let $T_u^{\mathrm{rmax}} = \arg\max_{T_u \in [T_{u,\mathrm{lo}}, T_{u,\max}]} \bar{R}(P_t^{\mathrm{hi}}, N, T_u)$ from Theorem~1 ($E_u = 0$). Subarray $N$ is QoS-feasible if and only if $\bar{R}(P_t^{\mathrm{hi}}, N, T_u^{\mathrm{rmax}}) \ge (1+\delta)R_{\min}$, in which case the feasible set $\mathcal{T}_{\mathrm{feas}}(N) = \{T_u \in [T_{u,\mathrm{lo}}, T_{u,\max}] : \bar{R}(P_t^{\mathrm{hi}}, N, T_u) \ge (1+\delta)R_{\min}\}$ is a single closed interval $[T_u^L, T_u^U]$.
			\item \emph{Exact Constrained Power Law:} For every $T_u \in [T_u^L, T_u^U]$, $\Phi_k(P_t, N, T_u)$ is strictly concave in $P_t$ and $\bar{R}$ is increasing in $P_t$. Defining $g(s) = (\beta_q N^2 \eta_{\mathrm{est}}/\sigma_n^2) e^{-\alpha_N s^2}$, the unique constrained global maximizer over $P_t$ is
			\begin{equation}
				P_t^*(T_u) = \operatorname{clip}\!\Big(P_t^{\mathrm{unc}}(T_u),\; \max\!\big(P_{\min}, P_t^{\mathrm{req}}(T_u)\big),\; P_t^{\mathrm{hi}}\Big),
				\label{eq:pt_opt}
			\end{equation}
			where $P_t^{\mathrm{unc}}(T_u)$ solves $\frac{B}{T_u\ln 2}\int_{\tau_p}^{T_u}\frac{g(s)}{1+g(s)P_t}\,ds = \frac{\mu_{\mathrm{sat}}}{\eta_{\mathrm{PA}}}$ and $P_t^{\mathrm{req}}(T_u)$ solves $\bar{R}(P_t, N, T_u) = (1+\delta)R_{\min}$ via safeguarded Newton steps. Hence maximizing $\Phi_k$ over $(P_t, T_u)$ reduces without loss of global optimality to 1D maximization of $\tilde{\Phi}_k(T_u) \triangleq \Phi_k(P_t^*(T_u), N, T_u)$ over $[T_u^L, T_u^U]$.
			\item \emph{Strong Queue Stability:} Assume a feasible stationary policy $(P_t^\dagger, N^\dagger, T_u^\dagger)$ satisfies (\ref{eq:c_rate})--(\ref{eq:c_dom}) with harvest slack $\bar{P}_j - \mathbb{E}[P_j^\dagger] \ge \epsilon > 0$ for $j \in \{\mathrm{sat}, \mathrm{RIS}\}$. If Algorithm~1 attains $\Phi_k$ within an additive 1D search tolerance $\eta_{\mathrm{grid}} \ge 0$ of the exact frame optimum $\Phi_k^*$, the virtual queues (\ref{eq:vqueue}) satisfy strong stability:
			\begin{align}
				&\limsup_{K\to\infty}\frac{1}{K}\sum_{k=0}^{K-1}\sum_{j\in\{\mathrm{sat},\mathrm{RIS}\}} \frac{\kappa_j}{B_j^{\max}} \mathbb{E}[Z_j(k)] \nonumber \\
				&\qquad \le \frac{C_0 + V_0(2 U_{\max} + \eta_{\mathrm{grid}})\Delta t + C_b}{\epsilon \Delta t} < \infty,
				\label{eq:strong_stab}
			\end{align}
			giving $\lim_{K\to\infty}\mathbb{E}[Z_j(K)]/K = 0$ and long-term solar balance $\limsup_{K\to\infty}\frac{1}{K}\sum_{k=0}^{K-1}\mathbb{E}[P_j(k)-\bar{P}_j(k)] \le 0$.
		\end{enumerate}
	\end{theorem}

	\begin{IEEEproof}
		See Appendix~C.
	\end{IEEEproof}

	\begin{table}[!t]
		\centering
		\footnotesize
		\begin{tabular}{@{}p{0.96\columnwidth}@{}}
			\toprule
			\textbf{Algorithm 1: Online FL-DPP Joint LEO-RIS Tracking Controller} \\
			\midrule
			\textbf{Input:} Pass state $(\varepsilon, d_{\text{SR}}, \omega_u, L_{\text{cld}})$, $\mathbb{I}_{\text{sun}}$, $G_{\text{sun}}$, $(B_{\text{sat}}, B_{\text{RIS}})$, $(Z_{\text{sat}}, Z_{\text{RIS}})$, running EE $\theta(k)$. \\
			1:\ Compute causality caps $P_{\text{sat}}^{\text{cap}}, P_{\text{RIS}}^{\text{cap}}$ via (\ref{eq:cap}) and additive dual prices $\mu_{\text{sat}}, \mu_{\text{RIS}}$ via (\ref{eq:mu_price}). \\
			2:\ Initialize $\Phi_{\text{best}} \leftarrow -\infty$ and active flag $\text{ok} \leftarrow \text{false}$. \\
			3:\ \textbf{for} each active subarray $N \in \mathcal{N}$ with $P_{\text{hold}}(N) < P_{\text{RIS}}^{\text{cap}}$ \textbf{do} \\
			4:\ \quad Compute $T_{u,\text{lo}}(N)$; find $T_u^{\text{rmax}}$ via Theorem~1 ($E_u=0$). \\
			5:\ \quad \textbf{if} $\bar{R}(P_t^{\text{hi}}, N, T_u^{\text{rmax}}) < (1+\delta)R_{\min}$ \textbf{then continue} \textbf{end if} \\
			6:\ \quad Bisect $[T_{u,\text{lo}}, T_u^{\text{rmax}}]$ and $[T_u^{\text{rmax}}, T_{u,\max}]$ to obtain exact feasible interval $[T_u^L, T_u^U]$. \\
			7:\ \quad Maximize $\tilde{\Phi}_k(T_u)$ over $[T_u^L, T_u^U]$ via 3-stage 1D grid refinement, evaluating exact $P_t^*(T_u)$ via (\ref{eq:pt_opt}) at each node. \\
			8:\ \quad \textbf{if} $\tilde{\Phi}_k(T_u^*) > \Phi_{\text{best}}$ \textbf{then} save $(P_t^*, N, T_u^*)$, $\Phi_{\text{best}} \leftarrow \tilde{\Phi}_k(T_u^*)$, $\text{ok} \leftarrow \text{true}$. \textbf{end if} \\
			9:\ \textbf{end for} \\
			10:\ Apply best tuple (or standby if $\text{ok} = \text{false}$); update $\theta(k+1)$, $B_j$, and $Z_j$ via (\ref{eq:batt}), (\ref{eq:vqueue}). \\
			\bottomrule
		\end{tabular}
	\end{table}

	Algorithm~1 requires no outer Dinkelbach loop per frame, since $\theta(k)$ updates online via FL-DPP. Evaluating (\ref{eq:rate}) with 8-point Gauss-Legendre quadrature reaches $10^{-11}$ accuracy. Across $|\mathcal{N}| = 14$ subarrays with 3-stage vectorized 1D refinement ($I_T = 16+12+12 = 40$ nodes) and $I_N = 6\text{--}7$ Newton steps per node, total complexity is $O(|\mathcal{N}| I_T I_N)$, running in about 14--16\,ms per frame in Python (and $\sim 40$\,ms in uncompiled MATLAB), under 0.4\% of a 10\,s frame. Section~V verifies that this 40-node 1D search achieves a $0.0000\%$ gap ($\eta_{\text{grid}} \approx 0$) against an $18\,000$-point 2D grid. For unweighted single-frame physical EE (used in Section~V benchmarks), embedding Steps~4--7 inside Dinkelbach's outer loop gives the same 1D precision on each inner problem.

	\section{Performance Evaluation}
	We validate the proposed controller via analytical checks, exact 2D Dirichlet and 25\,m near-field MC trials, single-pass trajectories, and ten-pass dual-battery stress tests. Table~\ref{tab:params} lists all system and FL-DPP parameters with sources for full reproducibility.

	We benchmark \textbf{Proposed (FL-DPP)} against four schemes under identical orbital passes, cloud attenuation traces, and DoA noise seeds: \textbf{EB-Joint} solves unweighted global physical EE ($\mu_{\text{sat}} = \mu_{\text{RIS}} = q$) without battery awareness and drops a frame if the chosen operating point exceeds either battery cap; \textbf{FR-Adapt} fixes full-panel $N = N_{\max}$ ($128\times 128$) while running the same FL-DPP controller over $(P_t, T_u)$; \textbf{FS-Full} fixes $N = N_{\max}$ and slow $T_u = 2.0$\,s with EE-optimal power control; and \textbf{FF-Full} fixes $N = N_{\max}$ and fast $T_u = 0.25$\,s. All schemes use the same $2\%$ Jensen guard margin $\delta = 0.02$.

	\begin{table}[!t]
		\centering
		\caption{Simulation and FL-DPP Control Parameters}
		\label{tab:params}
		\footnotesize
		\setlength{\tabcolsep}{3pt}
		\resizebox{\columnwidth}{!}{%
		\begin{tabular}{@{}lll@{}}
			\toprule
			\textbf{Parameter} & \textbf{Value} & \textbf{Source} \\
			\midrule
			Orbit $H$, $R_E$, mask $\varepsilon_{\min}$, peak $\varepsilon_{\max}$ & $550$, $6371$\,km; $20^\circ$, $52^\circ$--$82^\circ$ & \cite{3gpp38811, ali1998doppler} \\
			Ka-band $f_c$, $B$, $T_{\text{sys}}$, cloud $L_{\text{cld}}$ & $20$\,GHz, $20$\,MHz, $350$\,K, $0$/$1.5$/$2.5$\,dB & \cite{3gpp38811} \\
			Gains $G_t$, $G_r$, $G_{\text{el}}$, obliquity $F_r$ & $38.5$\,dBi, $22.0$\,dBi, $\pi$, $0.70$ & \cite{3gpp38811, tang2021wireless} \\
			RIS-UE $d_{\text{RU}}$, $|\Gamma|^2$, $b$-bit, $M \in \mathcal{M}$ & $25$\,m, $0.85$, $2$-bit, $24{:}8{:}128$ ($N_{\max}{=}16384$) & \cite{tang2021wireless, wu2020beamforming, wang2024reconfigurable} \\
			Sat.\ $\eta_{\text{PA}}$, $P_{\text{cir,sat}}$, $[P_{\min}, P_{\max}]$, stby & $0.35$, $2.0$\,W, $[0.2, 15.0]$\,W, $0.40$\,W & \cite{3gpp38811, isheden2012framework} \\
			RIS $P_{\text{stat}}$, $P_{\text{el}}$, $E_{\text{ctrl}}$, $e_{\text{sw}}$, stby & $0.30$\,W, $0.66$\,mW, $0.12$\,J, $0.15$\,mJ, $0.30$\,W & \cite{wang2024reconfigurable, ntontin2023wireless} \\
			Pilot $\tau_p$, $[T_{u,\min}, T_{u,\max}]$, $\sigma_u$, $R_{\min}$ ($\delta$) & $30$\,ms, $[0.08, 10]$\,s, $2.0$\,mrad, $40$\,Mbps ($2\%$) & \cite{zappone2021overhead, chen2022efficient, aghababaiyan20183d} \\
			RIS PV $A_{\text{pv}}$, $\eta_{\text{pv}}$, $B_{\text{RIS}}^{\max}$, idle & $0.065$\,m$^2$, $0.20$, $3.6$\,kJ ($1$\,Wh), $(P_{\text{harv}}^{\text{RIS}}{-}0.08)\,\text{W}{\times}180$\,s & \cite{tishchenko2023autonomous} \\
			Sat.\ slice $P_{\text{sol}}^{\text{sat}}$, $B_{\text{sat}}^{\max}$, idle, $\text{SoC}_0$/$\text{SoC}_{\min}$ & $10.5$\,W, $5.4$\,kJ ($1.5$\,Wh), $2$\,W$\times 200$\,s, $55$/$10\%$ & \cite{fraire2020battery, li2024battery} \\
			FL-DPP $\Delta t$, $V_0$, $\theta_0$, $(\kappa_s,\kappa_r)$, $(s_0,r_0)$ & $10$\,s, $1$\,J/Mb, $5$\,Mb/J, $(2.0,1.6)$, $(0.48,0.48)$ & \cite{neely2010stochastic} \\
			Barriers $(\rho_s^{\text{sun}},\rho_s^{\text{ecl}},\rho_r)$, $(\bar{P}_{\text{sat}},\bar{P}_{\text{RIS}})$ & $(2,18,16)$ (dimless); $5.2$\,W, $\max(1,0.92P_{\text{harv}}^{\text{RIS}})$ & \cite{neely2010stochastic} \\
			\bottomrule
		\end{tabular}}
	\end{table}

	\subsection{Analytical, Near-Field, and Aperture-Drift Validation}
\begin{figure*}[!t]
		\centering
		\subfloat[]{\includegraphics[width=0.46\textwidth]{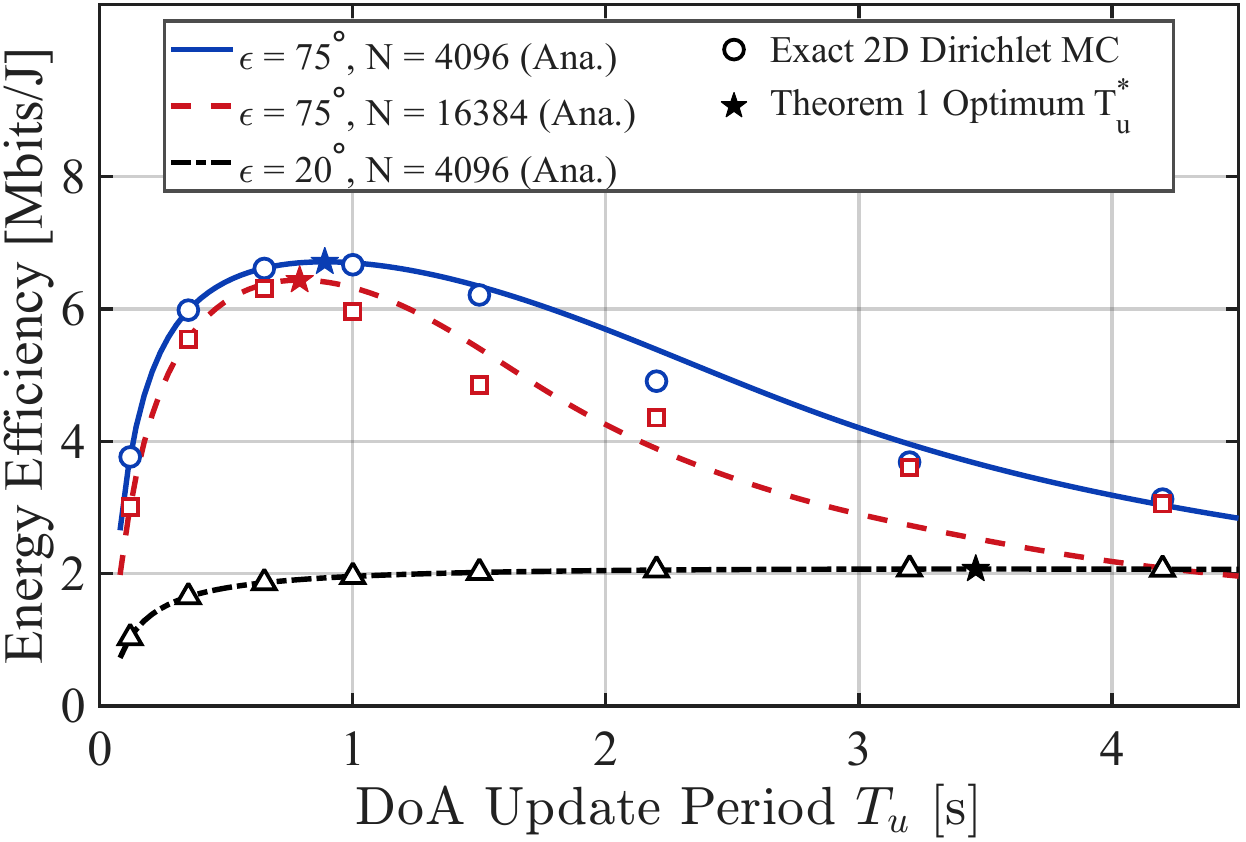}\label{fig:2a}}\hfill
		\subfloat[]{\includegraphics[width=0.46\textwidth]{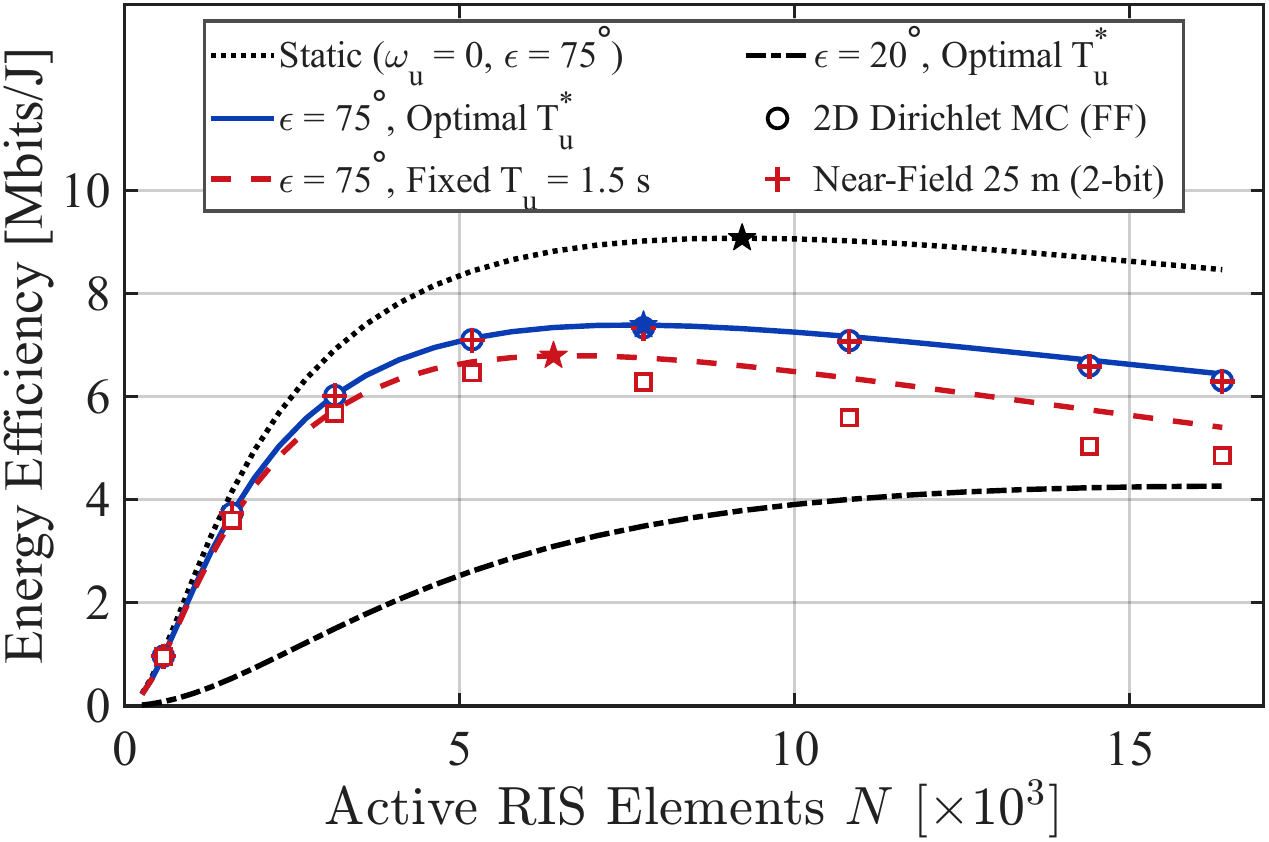}\label{fig:2b}}
		\caption{Single-instant physical trade-offs and MC validation ($P_t = 2.0$\,W): (a) EE versus DoA update period $T_u$ confirming Theorem~1's unique optimum $T_u^*$ against sample-first 2D Dirichlet MC; (b) EE versus active RIS size $N$, comparing static zero-slew ($\omega_u = 0$), peak-elevation LEO slew ($\varepsilon = 75^\circ$), low elevation ($\varepsilon = 20^\circ$), far-field 2D Dirichlet MC, and exact per-element 25\,m near-field 2-bit focusing.}
		\label{fig:physics}
	\end{figure*}

	Across 50 random orbital, aperture, and price states, Theorem~1's Newton root matches bounded golden search within $3.80\times 10^{-8}$ relative error. Across 36 elevation, subarray, and dual-price test cases, Theorem~3's 1D global solver achieves a $0.0000\%$ gap against an $18\,000$-point 2D brute-force grid. All MC markers in Fig.~\ref{fig:physics} compute sample-wise instantaneous rates first before averaging over 600 DoA noise trials (100 trials for per-element near-field sums).

	Fig.~\ref{fig:physics}(a) plots EE versus $T_u$ at peak elevation ($\varepsilon = 75^\circ$, $\omega_u = 13.37$\,mrad/s) and low elevation ($\varepsilon = 20^\circ$, $\omega_u = 1.24$\,mrad/s). Every curve confirms the unimodal shape of Theorem~1 (stars mark (\ref{eq:thm1}) roots): short $T_u$ suffers from pilot and switching cost, while long $T_u$ loses alignment to orbital drift. Analytical curves match sample-first 2D Dirichlet MC points with tight agreement across the optimal operating zone, diverging only when a full $128\times 128$ panel holds stale phases past its main lobe ($T_u > 1.2$\,s at $\varepsilon = 75^\circ$), where physical apertures fall even faster.

	Fig.~\ref{fig:physics}(b) isolates the two mechanisms behind Theorem~2 and validates the 25\,m near-field link. First, even with zero orbital motion ($\omega_u = 0$, dotted black), linear PIN-diode bias caps static EE at $N^* = 9216$ ($9.07$\,Mbits/J). Turning on orbital slew at peak elevation ($\varepsilon = 75^\circ$, solid blue) shifts the optimal subarray inward to $N^* = 7744$ ($M^* = 88$, $7.39$\,Mbits/J) and lowers EE by $19\%$; fixing $T_u = 1.5$\,s pushes the peak even lower toward $N^* \approx 6400$ while exact Dirichlet drops steeper than the Gaussian tail, consistent with (\ref{eq:nsnr}). Second, exact per-element 25\,m near-field 2-bit focusing markers (`+`) match far-field 2D Dirichlet MC (`o`) within $0.05\%$--$0.21\%$ across all $M \in [24, 128]$, preserving the interior peak at $N^* = 7744$ ($7.33$\,Mbits/J). At $\varepsilon = 20^\circ$, slow drift lets EE climb up to $N_{\max}$.

	\subsection{Dynamic Adaptation Across a Complete LEO Pass}
\begin{figure*}[!t]
		\centering
		\subfloat[]{\includegraphics[width=0.46\textwidth]{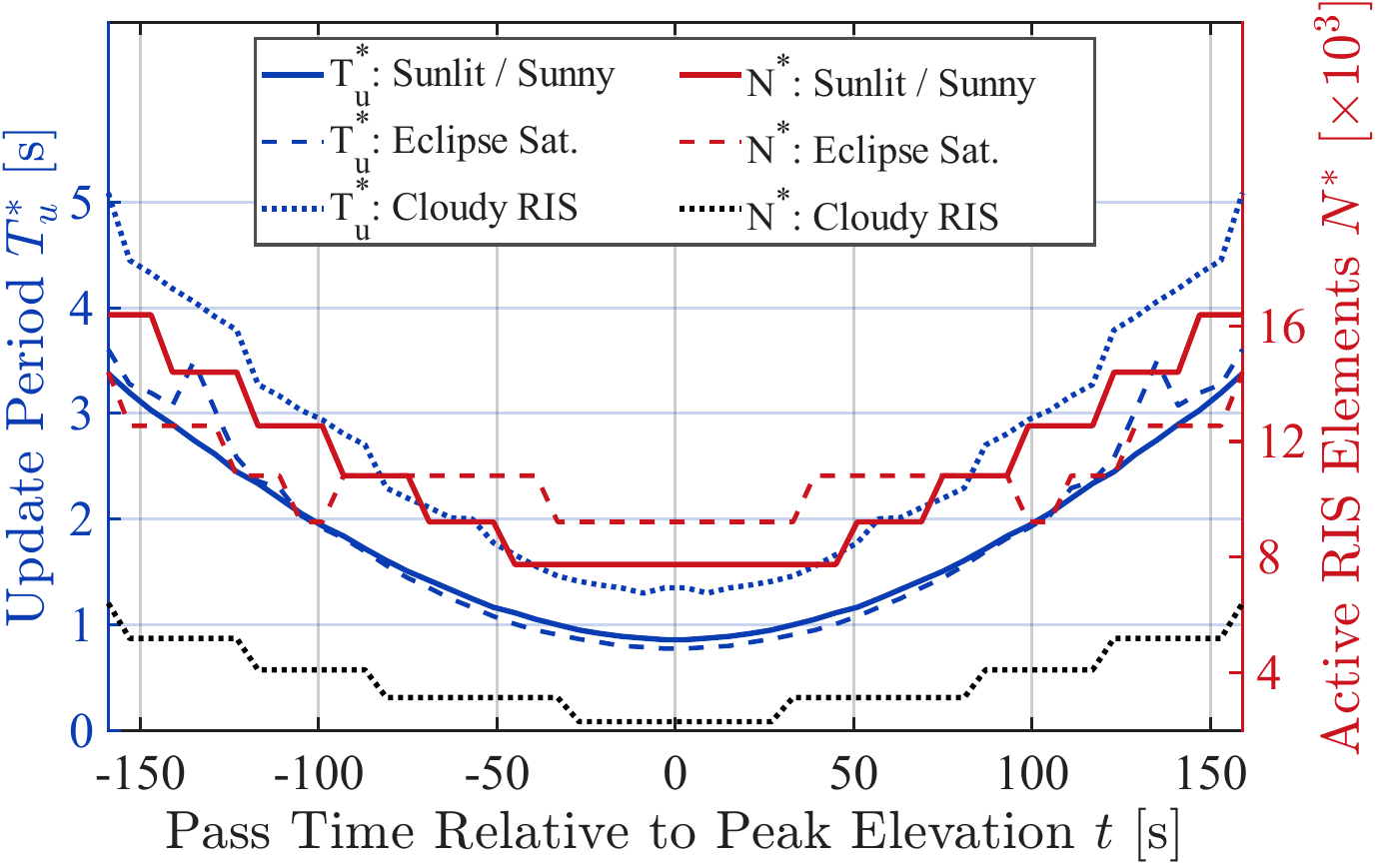}\label{fig:3a}}\hfill
		\subfloat[]{\includegraphics[width=0.46\textwidth]{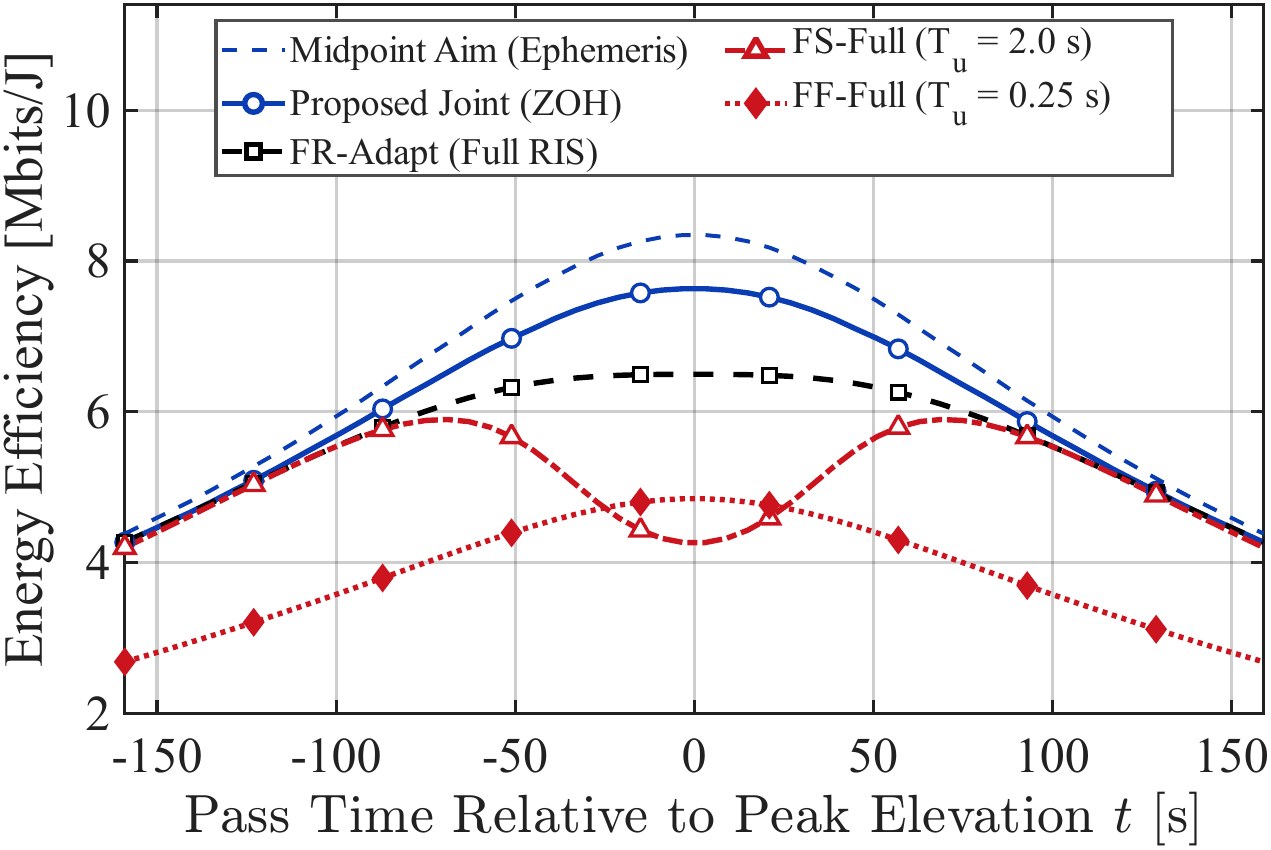}\label{fig:3b}}
		\caption{Dynamic adaptation across a complete LEO pass ($\varepsilon_{\max} = 75^\circ$, $[-159, 159]$\,s): (a) optimal DoA update period $T_u^*(t)$ (left axis) and active RIS size $N^*(t)$ (right axis) under nominal, satellite-eclipse, and cloudy-RIS regimes; (b) instantaneous physical EE compared against baselines and an ephemeris-aided midpoint-aiming reference.}
		\label{fig:pass}
	\end{figure*}

	Fig.~\ref{fig:pass} examines a full $318$\,s pass ($\varepsilon_{\max} = 75^\circ$) under nominal sunlit/sunny pricing, satellite eclipse ($\mu_{\text{sat}} = 20$, $\mu_{\text{RIS}} = 5.5$\,Mbits/J), and cloudy RIS ($\mu_{\text{sat}} = 5.5$, $\mu_{\text{RIS}} = 20$\,Mbits/J).

	In Fig.~\ref{fig:pass}(a), both $T_u^*(t)$ and $N^*(t)$ trace symmetric U-shaped trajectories centered at peak elevation ($t = 0$). Rising slew cuts nominal $T_u^*$ almost fourfold while shrinking $N^*$ from $16\,384$ to $7744$. Under satellite eclipse pricing, the RIS holds a larger subarray and refreshes faster to cut average satellite payload power by $51\%$; under cloudy-RIS pricing, the controller trims the RIS down to $2304$--$4096$ cells and lengthens $T_u^*$ to cut average RIS draw by $65\%$.

	Fig.~\ref{fig:pass}(b) compares pass-long physical EE. At peak elevation ($t = 0$), the fixed $2.0$\,s update interval reduces the EE of FS-Full, while FR-Adapt is bounded by full-panel bias power. The joint controller reaches $7.64$\,Mbits/J by adjusting both the update period and the active subarray size. Comparing with ephemeris-aided midpoint aiming ($\alpha_N \leftarrow \alpha_N/4$ with identical $(\tau_p, E_{\text{ctrl}})$ overhead to isolate beam prediction, dashed blue) shows that autonomous ZOH already achieves $94.3\%$ of midpoint-aiming pass-average EE ($6.13$ vs.\ $6.50$\,Mbits/J) without GNSS or attitude hardware. Evaluating rectangular $M_x \times M_y$ subarrays at peak elevation ($56\times 128$ yields $8.06$\,Mbits/J) also shows that orientation-invariant square subarrays capture $94.8\%$ of track-aligned rectangular gain without pass-azimuth alignment.

	\subsection{Multi-Pass Dual-Battery Benchmark and Sensitivity Audits}
	To stress both batteries over time, we simulate ten consecutive passes with peak elevations $\varepsilon_{\max} =$ [72, 58, 80, 65, 75, 52, 82, 68, 60, 76]$^\circ$, mixed sunlit and consecutive eclipse arcs (Passes~2--3, 6--7, 9 in eclipse), rooftop irradiance $G_{\text{sun}} =$ [660, 620, 540, 240, 170, 240, 480, 620, 640, 500]\,W/m$^2$ ($\pm 8\%$ jitter over five paired seeds), and correlated Ka-band cloud attenuation $L_{\text{cld}} =$ [1.5, 2.5, 1.5]\,dB on cloudy/overcast Passes~4--6 \cite{3gpp38811}.

	\begin{table*}[!t]
		\centering
		\caption{Ten-Pass Dual-Battery Stress Benchmark (Five-Seed Mean $\pm$ 95\% CI, 316 Frames/Run, 10\% Minimum SoC Reserve; R/S/Q: RIS Cap / Sat.\ Cap / QoS Outage)}
		\label{tab:bench}
		\footnotesize
		\resizebox{\textwidth}{!}{%
		\begin{tabular}{@{}lccccccccc@{}}
			\toprule
			\textbf{Scheme} & \textbf{Sys.\ EE} & \textbf{Avg.\ Rate} & \textbf{Sat.\ / RIS En.} & \textbf{Outage (R/S/Q)} & \textbf{Dropped Frames} & \textbf{Min SoC (S/R)} & \textbf{Mean $N$} & \textbf{Mean $T_u$} & \textbf{CPU} \\
			& [Mbits/J] & [Mbps] & [kJ] & [\%] & [per seed] & [\%] & [cells] & [s] & [ms] \\
			\midrule
			\textbf{Proposed} & $5.54 \pm 0.00$ & 75.9 & 18.69 / 24.62 & \textbf{0.0 $\pm$ 0.0} (0/0/0) & \textbf{[0,0,0,0,0]} & \textbf{15.7 / 23.3} & 9\,732 & 1.78 & 16.0 \\
			EB-Joint & $5.70 \pm 0.01$ & 80.5 & 19.20 / 25.41 & 10.4 $\pm$ 0.1 (8.7/1.7/0) & [33,33,33,32,33] & 10.2 / 10.0 & 11\,271 & 1.63 & 64.5 \\
			FR-Adapt & $5.23 \pm 0.09$ & 77.3 & 16.48 / 30.31 & 24.7 $\pm$ 1.2 (24.5/0/0.2) & [74,83,77,74,82] & 17.5 / 10.0 & 16\,384 & 2.22 & 1.1 \\
			FS-Full & $4.87 \pm 0.00$ & 74.8 & 18.22 / 30.26 & 23.4 $\pm$ 1.3 (19.9/3.5/0) & [69,79,73,70,78] & 9.2 / 10.0 & 16\,384 & 2.00 & 0.1 \\
			FF-Full & $3.46 \pm 0.01$ & 47.9 & 13.44 / 30.23 & 56.1 $\pm$ 0.7 (56.1/0/0) & [175,180,177,175,180] & 29.3 / 10.0 & 16\,384 & 0.25 & 0.1 \\
			\bottomrule
		\end{tabular}}
	\end{table*}

	Table~\ref{tab:bench} summarizes five-seed performance with 95\% confidence intervals on both EE and outage. Across five runs of 316 frames each, the proposed controller dropped zero frames, whereas EB-Joint dropped $32$--$33$ frames per run ($8.7\%$ RIS and $1.7\%$ satellite depletions), giving a paired outage reduction of $10.38 \pm 0.12$ percentage points. System EE was $5.54$\,Mbits/J for Proposed and $5.70$\,Mbits/J for EB-Joint (a $2.8\%$ trade-off), while Proposed kept both batteries above $15\%$ SoC and ran $4\times$ faster ($16.0$ vs.\ $64.5$\,ms/frame). Against full-panel FR-Adapt, Proposed gained $6\%$ in EE and cut outage by $24.7$ percentage points. In FS-Full, minimum satellite SoC dipped to $9.2\%$ (below the $10\%$ active reserve) because standby satellite draw ($0.40$\,W) continued during consecutive eclipse outage frames after active transmission stopped.

	\begin{figure*}[!t]
		\centering
		\subfloat[]{\includegraphics[width=0.46\textwidth]{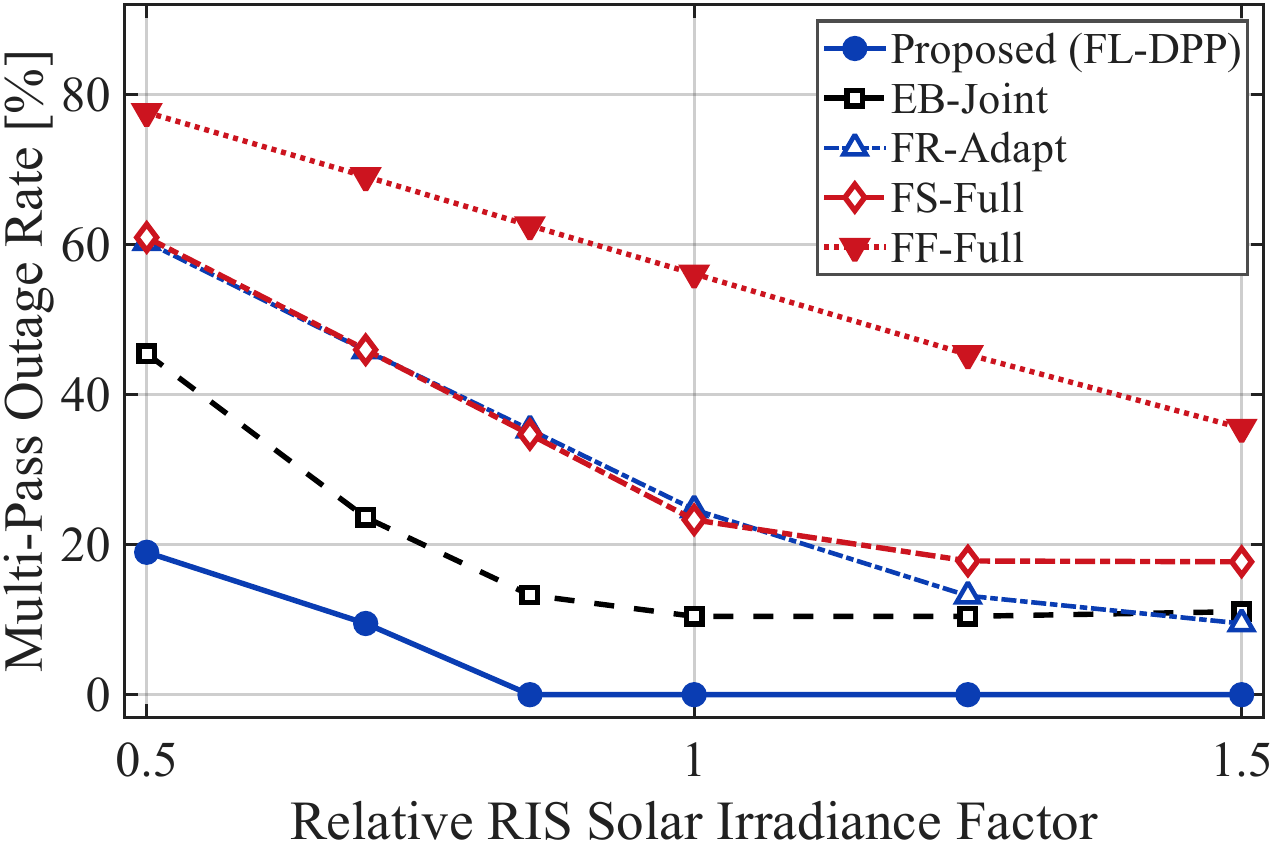}\label{fig:4a}}\hfill
		\subfloat[]{\includegraphics[width=0.46\textwidth]{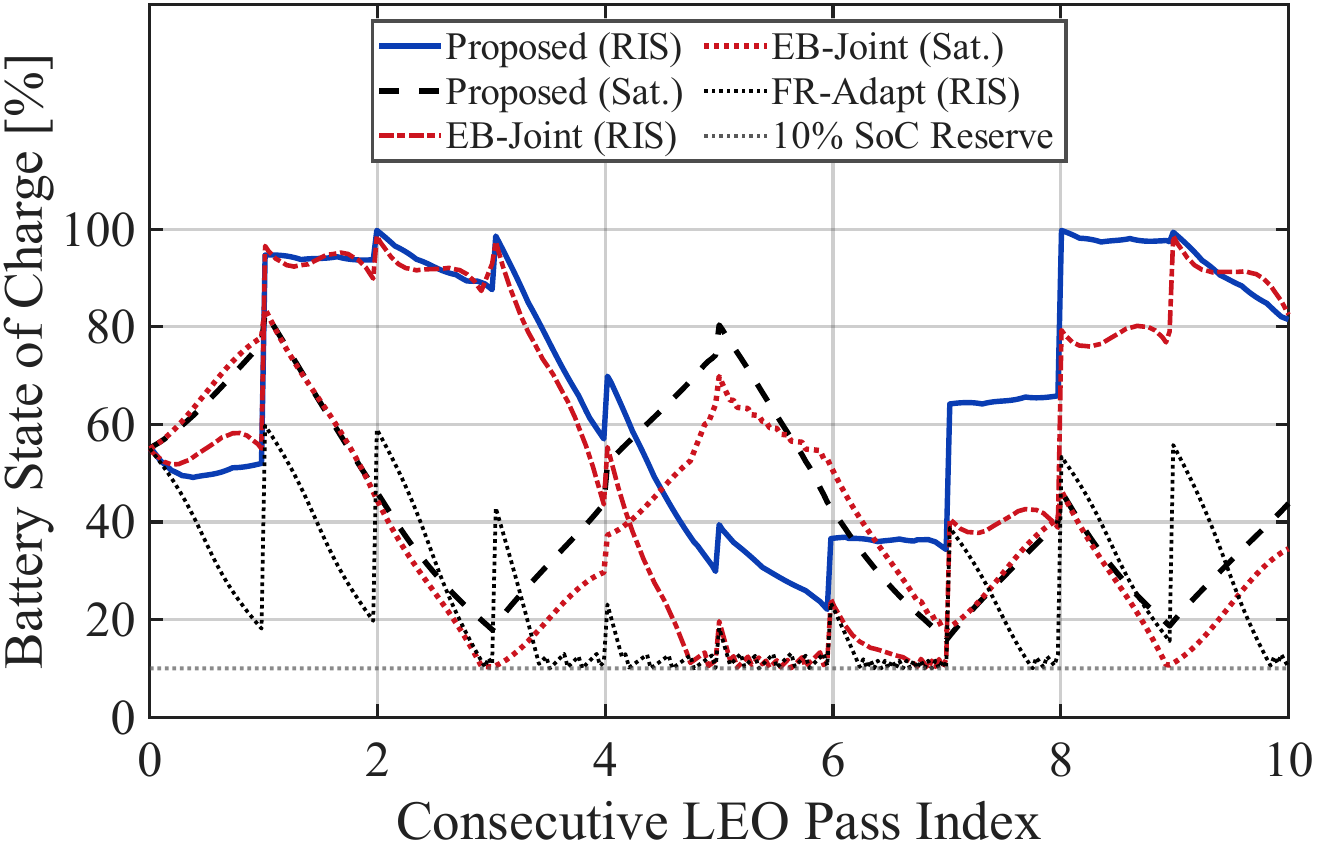}\label{fig:4b}}
		\caption{Multi-pass dual-battery resilience across ten consecutive LEO passes with correlated Ka-band cloud attenuation: (a) outage rate versus relative rooftop RIS irradiance; (b) satellite and RIS battery SoC trajectories at nominal irradiance ($g_{\text{scale}} = 1.0$) against the $10\%$ minimum SoC reserve.}
		\label{fig:multi}
	\end{figure*}

	Fig.~\ref{fig:multi}(a) sweeps rooftop irradiance from severe overcast ($0.5\times$) to bright sun ($1.5\times$). Proposed reaches $0.0\%$ outage for all factors $\ge 0.85$ and cuts severe overcast outage by more than half against EB-Joint ($19.0\%$ vs.\ $45.5\%$). At $1.5\times$ rooftop irradiance, EB-Joint still experiences about $11\%$ outage: higher solar harvest removes RIS outages during overcast eclipse Pass~6, eliminating unintended standby rest for the satellite so its battery discharges further across consecutive eclipses and hits the $10\%$ reserve threshold. Fig.~\ref{fig:multi}(b) shows the underlying battery trajectories at nominal irradiance: EB-Joint reaches the $10\%$ reserve on the satellite in Passes~3 and 9 and on the RIS across Passes~5--7, whereas Proposed shifts load onto the sunlit satellite under clouds and back onto the RIS during eclipse, holding both batteries above $15\%$ SoC throughout.

	Last, two sensitivity audits test parameter dependence. First, scaling PIN switching energy $e_{\text{sw}}$ down to $0.5\times$ ($0.075$\,mJ) and $0.1\times$ ($0.015$\,mJ) raises Proposed EE to $5.81$ and $6.09$\,Mbits/J (shortening mean $T_u^*$ to $1.53$ and $1.21$\,s) while preserving $0.0\%$ outage; even at $0.1\times e_{\text{sw}}$, EB-Joint, FR-Adapt, and FF-Full still suffer $7.1\%$, $18.1\%$, and $24.4\%$ outage (with FF-Full at $5.32$\,Mbits/J), confirming that our gains do not hinge on large $e_{\text{sw}}$. Second, auditing all 316 active frames of Proposed via sample-first 2D Dirichlet MC shows a mean Jensen rate gap of $0.29\%$ at $\sigma_u = 0.5$\,mrad and $0.54\%$ at nominal $\sigma_u = 2.0$\,mrad (max $1.40\%$), with $0/316$ ($0.00\%$) frames dropping below $R_{\min} = 40$\,Mbps thanks to the $2\%$ guard margin. At extreme $\sigma_u = 5.0$\,mrad, mean gap reaches $2.55\%$ ($6.01\%$ of boundary frames dip under $R_{\min}$, indicating a larger guard margin is needed there), while Proposed still preserves its EE lead over FR-Adapt ($5.28$ vs.\ $5.00$\,Mbits/J).

	\section{Conclusion}
	This paper presented a green Ka-band LEO satellite downlink assisted by a solar-powered rooftop RIS under orbital angular drift, correlated cloud attenuation, and Earth eclipse cycles. Uniting 3D slew kinematics, near-field-focused UPA beam narrowing, hardware-calibrated PIN-diode power, and dual batteries revealed two coupled limits: fast DoA updates drain the RIS, while slow updates or oversized apertures trigger beam drift that strains satellite eclipse power. We proved a marginal-rate stopping law for $T_u^*$, quantified both Gaussian and exact Dirichlet aperture-drift SNR ceilings, and developed a stable FL-DPP controller with exact 1D global updates in real time. Exact 25\,m near-field 2-bit MC validation preserved the interior aperture peak within $0.21\%$, and ten-pass dual-battery stress tests verified zero outage across both batteries alongside sustained gains across switching-energy and DoA-noise sweeps. Future work will extend this framework to multi-user scheduling, wideband beam squint, and rain-fade coding adaptation.

	\appendices

	\section{Proof of Theorem~1}
	Fix $(P_t, N)$ with $\omega_u(t) > 0$, so $\alpha_N > 0$, $P_b > 0$, and $E_u \ge 0$. Set $F(T_u) = B \int_{\tau_p}^{T_u} r(s)\, ds$ and $G(T_u) = P_b T_u + E_u$ on $(\tau_p, \infty)$. Since $\gamma_{\text{eff}}, \alpha_N > 0$, $r(s)$ is positive and decreasing for $s > 0$, with $r'(s) = -\frac{2\alpha_N s}{\ln 2}\frac{\gamma_{\text{eff}} e^{-\alpha_N s^2}}{1 + \gamma_{\text{eff}} e^{-\alpha_N s^2}} < 0$. Hence $F'(T_u) = B r(T_u) > 0$ and $F''(T_u) = B r'(T_u) < 0$, so $F$ is strictly concave and $G > 0$ is affine, proving strict quasiconcavity of $\text{EE}_w = F/G$.

	Differentiating gives $\frac{d\,\text{EE}_w}{d T_u} = \frac{B P_b}{(P_b T_u + E_u)^2} h(T_u)$, where $h'(T_u) = r'(T_u)(T_u + E_u/P_b) < 0$ on $(\tau_p, \infty)$. Since $h(\tau_p) = r(\tau_p)(\tau_p + E_u/P_b) > 0$ and $\lim_{T_u\to\infty} h(T_u) = -\int_{\tau_p}^{\infty} r(s)\, ds < 0$ (as $r(T_u) \le \frac{\gamma_{\text{eff}}}{\ln 2} e^{-\alpha_N T_u^2}$), $h(T_u) = 0$ has a unique root $T_u^* \in (\tau_p, \infty)$ satisfying (\ref{eq:marginal}). Strict quasiconcavity gives box optimum $\operatorname{clip}(T_u^*, T_{u,\text{lo}}, T_{u,\max})$; setting $E_u = 0$ yields $T_u^{\text{rmax}}$ for $\bar{R} = F/(T_u)$. \hfill $\blacksquare$

	\section{Proof of Theorem~2}
	1) For $c_N \sigma_u^2 \ll 1$, Gaussian main-lobe SNR satisfies $\ln \gamma^{\text{G}}(s; N) = \text{const} + 2\ln N - \frac{\pi^2 \omega_u^2 s^2}{12}(N - 1)$, giving
	\begin{equation}
		\partial_N \ln \gamma^{\text{G}} = \frac{2}{N} - \frac{\pi^2 \omega_u^2 s^2}{12}, \quad \partial_N^2 \ln \gamma^{\text{G}} = -\frac{2}{N^2} < 0,
	\end{equation}
	whose unique peak is $N_{\text{SNR}}^{\text{G}}(s) = 24 / (\pi^2 \omega_u^2 s^2)$. For exact 1D along-track drift at $t = 0$ ($\Delta u_x = \omega_u s$, $\Delta u_y = 0$), the small-angle form $\sin(\frac{\pi}{2}\Delta u_x) \approx \frac{\pi}{2}\Delta u_x$ turns (\ref{eq:dirichlet}) into $N^2 G_{\text{UPA}} \propto M^2 \sin^2(\frac{\pi}{2} M \omega_u s)$ $\propto z^2 \sin^2 z$ with $z = \frac{\pi}{2} M \omega_u s$. Inside the main lobe $z \in (0, \pi)$ (i.e., $N < 4/(\omega_u^2 s^2)$), $z \sin z > 0$ has a single peak where $\frac{d}{dz}(z \sin z) = \sin z + z \cos z = 0$, giving $\tan z_0 = -z_0$ ($z_0 \approx 2.0288$) and $N_{\text{SNR}}^{\text{exact}}(s) = M^2 = 4 z_0^2 / (\pi^2 \omega_u^2 s^2)$.

	2) For any $\sigma_u \ge 0$, $\bar{R} \le B \log_2(1 + P_t \beta_q N^2/\sigma_n^2) = O(\ln N)$, while weighted power grows as $\Omega(N)$ whenever $P_{\text{el}} > 0$ or $e_{\text{sw}} > 0$. Since $\text{EE}_w(N) > 0$ is continuous and $O((\ln N)/N) \to 0$, it attains a finite global peak $N^* < \infty$. \hfill $\blacksquare$

	\section{Proof of Theorem~3}
	1) By Theorem~1 ($E_u = 0$), $\bar{R}(P_t^{\text{hi}}, N, T_u)$ is strictly quasiconcave on $[T_{u,\text{lo}}, T_{u,\max}]$ with unique peak $T_u^{\text{rmax}}$. Hence its upper level set $\mathcal{T}_{\text{feas}}(N) = \{T_u : \bar{R}(P_t^{\text{hi}}, N, T_u) \ge (1+\delta)R_{\min}\}$ is non-empty iff $\bar{R}(P_t^{\text{hi}}, N, T_u^{\text{rmax}}) \ge (1+\delta)R_{\min}$, and is convex in $\mathbb{R}$, i.e., a closed interval $[T_u^L, T_u^U]$.

	2) Fix $T_u \in [T_u^L, T_u^U]$. Differentiating (\ref{eq:obj}) under the integral sign yields
	\begin{align}
		\frac{\partial \Phi_k}{\partial P_t} &= \frac{B}{T_u \ln 2} \int_{\tau_p}^{T_u} \frac{g(s)}{1 + g(s) P_t}\, ds - \frac{\mu_{\text{sat}}}{\eta_{\text{PA}}}, \\
		\frac{\partial^2 \Phi_k}{\partial P_t^2} &= -\frac{B}{T_u \ln 2} \int_{\tau_p}^{T_u} \frac{g(s)^2}{(1 + g(s) P_t)^2}\, ds < 0,
	\end{align}
	so $\Phi_k$ is strictly concave in $P_t$. Since $\partial \bar{R}/\partial P_t > 0$ and $T_u \in [T_u^L, T_u^U]$, the QoS floor $\bar{R} \ge (1+\delta)R_{\min}$ is equivalent to $P_t \ge P_t^{\text{req}}(T_u) \le P_t^{\text{hi}}$. Maximizing a strictly concave 1D function over $[\max(P_{\min}, \allowbreak P_t^{\text{req}}(T_u)),\, P_t^{\text{hi}}]$ yields (\ref{eq:pt_opt}) as its sole optimum, so $\max_{(P_t,T_u)}\Phi_k = \max_{T_u \in [T_u^L, T_u^U]} \tilde{\Phi}_k(T_u)$ over the full feasible set.

	3) For $L(\mathbf{Z}) = \frac{1}{2}\sum_j \frac{\kappa_j}{B_j^{\max}} Z_j^2$, squaring (\ref{eq:vqueue}) via $([x]^+)^2 \le x^2$ yields
	\begin{equation}
		\Delta L(k) \le C_0 + \sum_j \frac{\kappa_j \Delta t}{B_j^{\max}} Z_j(k) \mathbb{E}[P_j(k) - \bar{P}_j(k) \mid \mathbf{Z}(k)],
	\end{equation}
	where $C_0 < \infty$ bounds squared frame energy increments on the compact action space. Because standby power satisfies $P_{\text{sat}}^{\text{stby}} + P_{\text{RIS}}^{\text{stby}} > 0$ and $\bar{R}(a) \le R_{\max}$, the running ratio $\theta(k)$ stays bounded ($\theta(k) \le \theta_{\max}$), so $U(a) = \bar{R}(a) - \theta(k)(P_{\text{sat}}(a)+P_{\text{RIS}}(a))$ satisfies $|U(a)| \le U_{\max} < \infty$. Because $\text{SoC}_j(k) \ge 0$ (even if standby draw dips SoC under $\text{SoC}_{\min}$), the dimensionless SoC barrier $b_j(k) = \rho_j(k)\big([s_{0,j}-\text{SoC}_j(k)]^+ / (s_{0,j}-\text{SoC}_{\min})\big)^2$ is bounded by $\tilde{\rho}_j^{\max} = \rho_j^{\max}\big(s_{0,j}/(s_{0,j}-\text{SoC}_{\min})\big)^2$, giving $C_b \triangleq \Delta t \sum_j \tilde{\rho}_j^{\max} P_j^{\max} < \infty$ (in Joules). Under Neely's $C$-additive approximation \cite{neely2010stochastic}, if Algorithm~1's 1D search attains $\Phi_k(a^*(k)) \ge \Phi_k^* - \eta_{\text{grid}}$, then $a^*(k)$ minimizes $\sum_j \frac{\kappa_j \Delta t}{B_j^{\max}} Z_j(k) P_j(a) - V_0 \Delta t U(a) + \Delta t \sum_j b_j(k) P_j(a)$ to within $V_0 \eta_{\text{grid}}\Delta t$ over all feasible actions, including $a^\dagger$ (which satisfies per-frame caps and $\mathbb{E}[P_j(a^\dagger) - \bar{P}_j] \le -\epsilon < 0$). Comparing $a^*(k)$ against $a^\dagger$ inside the drift bound and using $b_j(k) P_j \ge 0$ yields
	\begin{equation}
		\Delta L(k) \le C_0 + V_0(2 U_{\max} + \eta_{\text{grid}})\Delta t + C_b - \epsilon \Delta t \sum_j \frac{\kappa_j}{B_j^{\max}} Z_j(k).
	\end{equation}
	Taking expectations, telescoping from $k=0$ to $K-1$, and dividing by $\epsilon \Delta t K$ yields (\ref{eq:strong_stab}), proving strong stability, $\mathbb{E}[Z_j(K)]/K \to 0$, and long-term solar balance \cite{neely2010stochastic}. \hfill $\blacksquare$

	\bibliographystyle{IEEEtran}
	\bibliography{references}

\end{document}